\documentclass[conference]{IEEEtran}
\IEEEoverridecommandlockouts
\usepackage[top=0.7in, bottom=1in, left=0.63in, right=0.63in]{geometry}
\usepackage{cite}
\usepackage{amsmath,amssymb,amsfonts}
\usepackage{algorithmic}
\usepackage{graphicx}
\usepackage{textcomp}
\usepackage{xcolor}
\usepackage{siunitx}
\usepackage{booktabs}
\usepackage{multirow}
\usepackage{stfloats}
\def\BibTeX{{\rm B\kern-.05em{\sc i\kern-.025em b}\kern-.08em
    T\kern-.1667em\lower.7ex\hbox{E}\kern-.125emX}}
\begin{document}

\title{
Improving Power Flow Solution Quality \\via Slack Bus Selection
% Impact of Slack Bus Selection on AC Power Flow Convergence and Bound Violations
}

\author{
\IEEEauthorblockN{Anna Van Boven}
\IEEEauthorblockA{\textit{University of Colorado Boulder} \\
Boulder, CO, USA \\
anna.vanboven@colorado.edu}
\and
\IEEEauthorblockN{Kyri Baker}
\IEEEauthorblockA{\textit{University of Colorado Boulder} \\
Boulder, CO, USA \\
kyri@colorado.edu}
}

\maketitle

\begin{abstract}
The slack bus plays a crucial role in power system analysis. 
The slack generator accommodates the overall mismatch between generation and consumption, and thus is often chosen to be one of the largest generators in a given network. 
However, the location of the slack bus can significantly impact the robustness and feasibility of the AC power flow solution: a poor slack bus choice can result in higher rates of power flow nonconvergence, high voltage or reactive power bound violations, or increased line  losses. In this study, we perform an empirical analysis on how the slack bus location impacts these metrics in large power systems under heavy loading scenarios. The proposed slack bus selection framework is designed to maximize the system loading while decreasing the magnitude of solution violations and line losses. 
% In AC power flow, where a series of nonlinear equations are solved to determine voltages and reactive power injections, given generator active power setpoints and voltage magnitudes, the slack generator(s) provide a degree of freedom necessary for the system to solve. 
% The slack generator accommodates mismatches in power balance at each node as well as the overall mismatch between generation and consumption, and thus is often chosen to be one of the largest generators in a given network. 
% The importance of choosing the slack bus is illustrated using loading scenarios that are generated to be close to voltage collapse.
\end{abstract}


\let\thefootnote\relax\footnotetext{This research is supported by National Science Foundation awards 2041835
and 2242930.}

\section{Introduction}
Finding a solution to AC power flow (PF) can be challenging for scenarios where networks are very heavily loaded and/or close to voltage collapse \cite{SingularJ05, Wang00}. Homotopy-based methods or continuation power flow methods can be used to find solutions in these challenging cases \cite{Cvijic12,trias2015fundamentalsholomorphicembeddingloadflow}, but are often too slow to be used in operations. Even in the case where a solution is found, this solution may violate bounds on voltage magnitude or reactive power generation, as inequalities are not included in the AC power flow system of equations \cite{vanboven26}. Towards these challenges, we aim to understand the impact of slack bus location on AC power flow solution quality, which encompasses both convergence and bound violations. 
% Towards these challenges, we aim to understand the impact of slack bus choice on AC power flow convergence (with conventional solvers) and bound violations.

The slack bus is a concept in AC power flow analysis which serves two primary purposes: first, it provides the reference for the complex voltage angle. Second, it supplies the additional real and reactive power to account for the mismatch in consumption in demand. The slack bus location is therefore important because it determines where this mismatch in power is located, which impacts how power flows throughout the network.
% a reference for the complex voltage angle; \textbf{a computational degree of freedom for the system of equations}; and a physical location of generator(s) which can account for mismatches in consumption and demand. 
The slack bus can also represent an ``external grid'' for which a network either exports or imports power. In this case, the location is usually determined by physical borders and connections between grid control areas and cannot be changed, and so we cannot optimize its location.

The selection of the slack bus is an important one. Computationally, it can affect AC power flow convergence rates and bound violations (since AC power flow solves a set of equations, and does not inherently include inequality constraints). Slack bus selection alone can also lower operational losses significantly, with some studies indicating 10\% lower losses with optimal location selection \cite{ColettaJ17}. In real networks, the slack bus and fuel type of connected generators can and do change over time: for example, until 2016, ERCOT's slack bus was a coal plant, and since then has changed to a nuclear plant \cite{ERCOTslack} at a different location. These decisions ultimately impact power flow convergence, voltage magnitude violations, and reactive power generation violations.
Many analyses have been performed regarding slack bus selection or implementation. Previous studies have been implemented on small test networks under 100 buses \cite{Sairaj20, exposito04, Fiasorgbor23}. These studies also vary both in their definition of the optimal slack bus and in their slack bus implementation. In \cite{ColettaJ17}, the slack bus is selected to minimize transmission losses. In \cite{exposito04}, the slack bus dynamically changes with each instance to minimize the system's power imbalance. In \cite{Sairaj20}, a distributed slack framework is used to minimize overall network error. The analysis introduced in this paper selects the slack bus that increases system stability and improves the AC power flow solution by reducing boundary violations. This is most similar to the work performed in \cite{Fiasorgbor23}, which determined that in an unstable system, the slack bus has a significant impact on voltage violations and active power losses.

In this paper, we perform a comprehensive analysis of the impact of slack bus selection on power flow solution quality for challenging loading scenarios. In particular, we study power system test cases up to 6,495 buses that experience power flow nonconvergence at much higher rates. 
A variation on continuation power flow (CPF) is performed to determine the impact of slack bus location on the system's ability to withstand heavy loading scenarios. 
% Challenging AC power flow cases (those close to voltage collapse) are generated, and the impact of slack bus selection is illustrated with respect to the rate of convergence of these cases. 
As secondary metrics, we report the magnitude of bound violations, as well as the change in  line losses that occur from a particular slack bus selection. 
% Finally, we present a slack bus location selection criteria that maximizes the rate of convergence while minimizing bound violations and line losses.
The results demonstrate how implementing this selection criteria can easily improve the quality of the AC power flow solutions found in heavily-stressed networks.
% The results show how implementing this selection criteria can lead to a much more stable power system that is more computationally feasible.
% The results indicate that because individual AC power flows are relatively cheap to run, even on very large networks, the brute-force analysis can actually provide a very valuable tool for helping improve power flow convergence over optimization-based methods.
We hope this paper therefore provides a useful reference for users of these common synthetic networks.

\section{Stress-Test Methology}

This section discusses the methodology used to find the point of maximum loading for a power system test case under a given slack bus assignment. 

\subsection{Stress Scenarios and the Nose-Point Loading Factor}
\label{sec:stress}

The voltage stability of a power network is  characterized by its power-voltage (PV) curve: a plot of a bus's voltage magnitude against a scalar loading factor $\lambda$ that uniformly scales all active and reactive setpoints in the system from their base-case values~\cite{ajjarapu1992, cutsem1998}. Each system loading has two power flow solutions: the high-voltage solution (the upper branch of the curve), and the low-voltage solution (the lower branch of the curve). At $\lambda = 1$, the Newton-Raphson (NR) solver converges to the solution on the upper branch. As $\lambda$ increases from unity, system voltages decrease gradually while the system remains within a feasible operating region. The upper and lower branches meet at this so-called ```nose point'', which is defined as the point where the power flow Jacobian becomes singular \cite{Sauer90, canizares1993}

\begin{figure}
    \centering
    \includegraphics[width=1\linewidth]{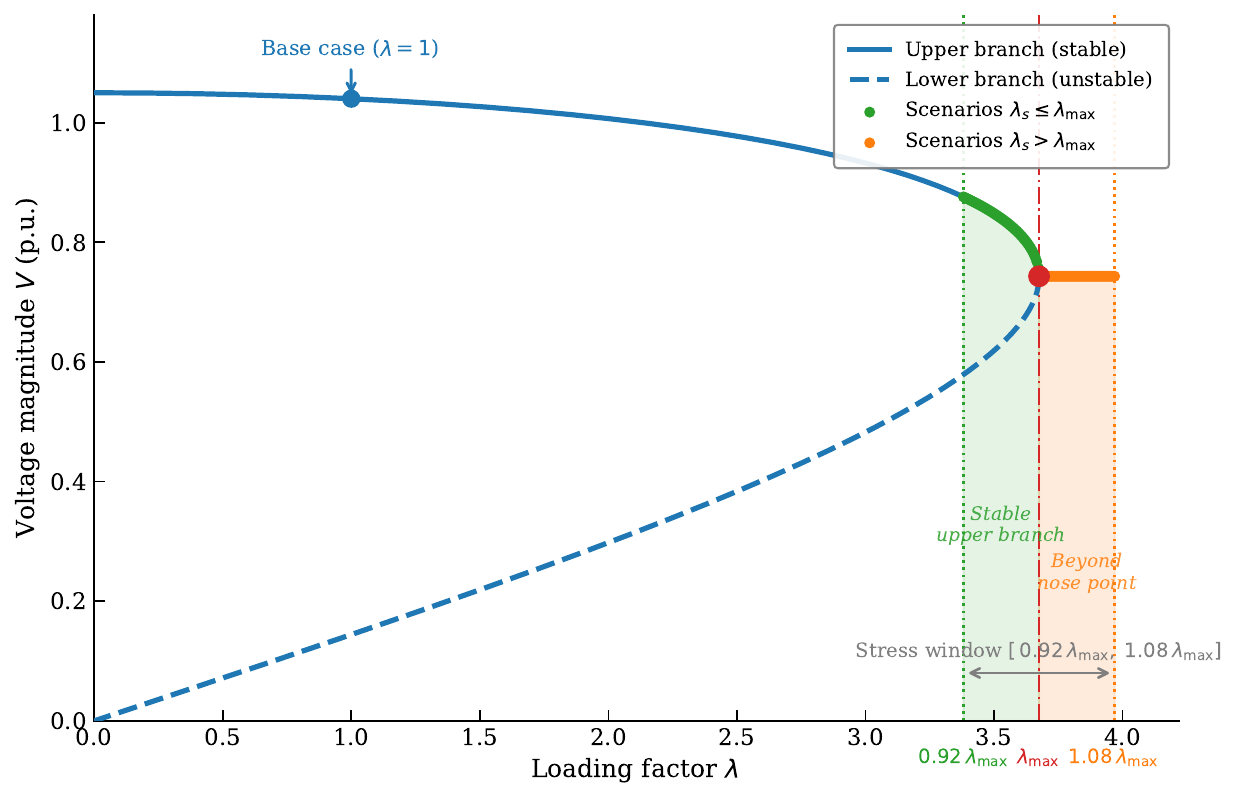}
    \caption{An illustrative PV curve at a hypothetical bus, showing voltage magnitude as a function of a load multiplier $\lambda$. The maximum loading $\lambda_{max}$ is a function of a particular slack bus location.}
    \label{fig:PVcurve}
\end{figure}

% Beyond this point the physical system would experience voltage collapse; mathematically, no solution to the AC power flow equations exists on the upper branch.
An illustration with the bounds for scaling $\lambda$ used in this paper is shown in Fig. \ref{fig:PVcurve}. 
% The PV curve changes for each slack bus location, with the nose point defined as the point where the power flow Jacobian becomes singular .
As the partial derivatives of the Jacobian change depending on which bus is the slack, it is possible that this point of singularity can be pushed lower or higher depending on slack location.
It is important to note that while each bus has a different PV curve, all have the same $\lambda_{max}$ (the point at which the Jacobian becomes singular is a global property).
The following equations are used to scale the real and reactive setpoints at each iteration $i$. 
\begin{align}
    \label{eq:p_scale} P_i &= P_{i-1} \cdot \lambda_i \\
    \label{eq:q_scale} Q_i &= Q_{i-1} \cdot \lambda_i 
\end{align}

% The nose point of the PV curve cannot be optimized directly, as there is no analytical expression for $\lambda_{max}$ as a function of slack bus location.

\paragraph{Jacobian singularity at the nose point}
The AC power flow is written as the nonlinear system
$\mathbf{f}(\mathbf{x},\lambda) = \mathbf{0}$,
where $\mathbf{x} \in \mathbb{R}^{2|\mathcal{N}|-2}$ stacks bus voltage
magnitudes and angles (excluding the slack bus reference),
and $\lambda \in \mathbb{R}_{>0}$ is the load scaling factor.
The NR update at iteration $k$ is

\begin{equation}
  \mathbf{x}^{(k+1)}
  \;=\; \mathbf{x}^{(k)}
        - \mathbf{J}\!\left(\mathbf{x}^{(k)}\right)^{-1}
          \mathbf{f}\!\left(\mathbf{x}^{(k)}, \lambda\right),
\end{equation}

\noindent
which stops updating when either $\mathbf{f}(\mathbf{x}^{(k)},\lambda) = 0$ (a solution is found) or $\mathbf{J}\!\left(\mathbf{x}^{(k)}\right)^{-1}$ has a row of 0s (meaning $\mathbf{J}\!\left(\mathbf{x}^{(k)}\right)$ is singular).
% which requires $\mathbf{J}$ to be non-singular.
As $\lambda \to \lambda_{\max}$, the smallest singular value of $\mathbf{J}$
approaches zero which causes oscillations in the NR update steps ~\cite{canizares1993, dobson1992},
% $\det(\mathbf{J}) \to 0$, 
and the algorithm struggles to converge. 
% and NR loses its ability to produce a convergent iterate without relying on another technique (e.g. a pseudoinverse). 
% This is not a deficiency of the solver; it is a direct consequence of the power flow equations having no real solution above the nose point. 
\paragraph{Continuation Power Flow Implementation}
Continuation power flow (CPF) is a method used to determine the maximum system loading value, $\lambda_{\max}$ \cite{ajjarapu1992}. The traditional implementation of this method uses a predictor--corrector scheme to trace the full PV curve through the point of Jacobian singularity. As described in Subsection \ref{sec:stress}, the loading factor $\lambda$ is typically applied to both the system  load and generation setpoints. Since the purpose of this work is to determine which slack bus can increase system stability for research purposes, we instead apply $\lambda$ only to the system active and reactive loads, run DC-OPF to determine the optimal generation setpoints, then run AC-PF to obtain the reactive power and voltage setpoints corresponding to these dispatch values. A similar approach is taken in \cite{cpf_constraints}, where the CPF is formulated as an optimization problem with generator limits as constraints. 

When CPF is being used in real-time to perform a stability assessment of a given generator dispatch, the traditional CPF method is sufficient. However, for an offline analysis of the power system, this method has limitations.
With the traditional CPF, the relationship between generation sources and load remains constant. The traditional method therefore determines how much the system load can be increased without creating instability along a pre-determined combination of electrical paths. 
The solution obtained from this method will disregard system constraints, producing results that are unlikely to occur. In contrast, running DC-OPF offers two improvements to the CPF methodology: first, it finds an optimal generation dispatch that meets the system's load, stress-testing the system under realistic operating conditions. Second, it adheres to the DC-OPF constraints; thermal limits are less likely to be violated, and generator bounds are met.

\paragraph{Binary search for $\lambda_{\max}$}
As a relatively quick heuristic, we implement a binary search algorithm to find the point of nonconvergence. 
Starting from the interval $[\lambda_{\mathrm{lo}}, \lambda_{\mathrm{hi}}] = [1.0, 5.0]$,
the bisection procedure evaluates the midpoint

\begin{equation}
  \lambda^{(k)} \;=\; \frac{\lambda_{\mathrm{lo}}^{(k)} + \lambda_{\mathrm{hi}}^{(k)}}{2}
\end{equation}

\noindent
at each iteration $k$ by scaling all loads to $\lambda^{(k)}$ and
attempting a standard DC-OPF and NR power flow with a fixed slack bus.
If NR converges, $\lambda_{\mathrm{lo}}$ is updated to $\lambda^{(k)}$
and the last successful value is recorded; otherwise if the DC-OPF or the NR fails to converge,
$\lambda_{\mathrm{hi}}$ is updated to $\lambda^{(k)}$.
After $n = 10$ bisection steps the interval half-width is

\begin{equation}
  \frac{\lambda_{\mathrm{hi}} - \lambda_{\mathrm{lo}}}{2^n}
  \;=\; \frac{4.0}{1024}
  \;\approx\; 0.0039,
\end{equation}

\noindent
so $\lambda_{\max}$ is located to within approximately $\pm 0.39\%$ of the
full scaling range.
This precision  requires only $n = 10$ power flow solves per candidate bus rather
than the many dozens required by a full continuation power flow.

\section{Problem Setup and Metrics}

\subsection{Notation and Problem Setup}
Let $\mathcal{N}$ denote the set of buses and $\mathcal{G} \subseteq \mathcal{N}$
the set of generator buses eligible to serve as the slack bus.
The \emph{default} slack bus $b^{*}_{\mathrm{def}} \in \mathcal{G}$ is the bus assigned by the original case data, and the \emph{optimized} slack bus $b^{*}_{\mathrm{opt}} \in \mathcal{G}$ is the location with the highest loading factor, $\lambda_{\max}^{b_{opt}^*}$.

\subsection{Violation Metrics}

Violations are counted for scenarios where the DC-OPF was feasible and the AC-PF converged.

\paragraph{Voltage violations}
For a converged scenario  with slack bus $b$, let $V_i^{(s)}$ be the
per-unit voltage magnitude at bus $i$.  Each bus has lower and upper voltage limits $[\underline{V}_i,\, \overline{V}_i]$ respectively, representing the allowable voltage magnitude bounds for transmission networks.  The  voltage count and voltage violation magnitude are defined as
\begin{align}
    \nu_v(b) &= \sum_{i \in \mathcal{N}} \mathbf{1} \left[ V_i < \underline{V_i} \cup V_i > \overline{V_i} \right]\\
    \mu_V(b) &= \frac{\sum_{i \in \mathcal{N}} (0 \vee( V_i - \overline{V_i}) + 0 \vee  (\underline{V_i} - V_i)  )}{\nu_V(b)},
\end{align}
% \begin{align}
%     \nu_v(b,s) &= \sum_{i \in \mathcal{N}} \mathbf{1} \left[ V_i^{(s)} < \underline{V_i} \cup V_i^{(s)} > \overline{V_i} \right]\\
%     \mu_V(b,s) &= \frac{\sum_{i \in \mathcal{N}} (\text{max}(0, V_i^{(s)} - \overline{V_i}) + \text{max}(0,  \underline{V_i} - V_i^{(s)} ) )}{\nu_V(b,s)},
% \end{align}
% \begin{equation}
%   \nu_V(b, s) \;=\;
%   \sum_{i \in \mathcal{N}}
%   \mathbf{1}\!\left[V_i^{(s)} < \underline{V}_i
%                \;\cup\;
%                V_i^{(s)} > \overline{V}_i\right],
% \end{equation}

\noindent
where the voltage violation magnitude is averaged over all buses with a voltage bound violation. The wedge operator $\vee$ represents the maximum of the two values.

% \begin{equation}
%   \label{eq:Vtotal}
%   \mathcal{V}_V(b) \;=\; \sum_{s \in \mathcal{S}(b)} \nu_V(b, s).
% \end{equation}

\paragraph{Reactive power violations}
Reactive power violations are defined similarly.
Let $Q_{g}^{(s)}$ be the reactive power output of generator $g \in \mathcal{G}$, with limits $[\underline{Q}_g,\, \overline{Q}_g]$.
The  reactive violation count and reactive violation magnitude are 
\begin{align}
    \nu_Q(b) &= \sum_{g \in \mathcal{G}\setminus \{b\}} \mathbf{1} \left[ Q_g < \underline{Q_g} \cup Q_g > \overline{Q_g} \right]\\
    \mu_Q(b) &= \frac{\sum_{g \in \mathcal{G}\setminus \{b\}} (0 \vee (Q_g - \overline{Q_g}) + 0 \vee ( \underline{Q_g} - Q_g ) )}{\nu_Q(b)},
\end{align}
% \begin{equation}
%   \nu_Q(b, s) \;=\;
%   \sum_{g \in \mathcal{G} \setminus \{b\}}
%   \mathbf{1}\!\left[Q_{g}^{(s)} < \underline{Q}_g
%                \;\cup\;
%                Q_{g}^{(s)} > \overline{Q}_g\right],
% \end{equation}

\noindent
where the slack bus $b$ itself is excluded since it absorbs the system mismatch
and is not subject to reactive limits during the power flow.  Here, we do not invoke solver options such as \texttt{enforce\_qlims}, which performs PV/PQ bus switching if reactive power bounds are violated at a generator bus. This complicates the comparison of bound violation metrics across cases and samples.

\paragraph{Real power violations}
Real power violations will be briefly discussed while comparing CPF methods. 
Let $P_{g}$ be the real power setpoint for generator $g \in \mathcal{G}$, with limits $[\underline{P}_g,\, \overline{P}_g]$.The percentage of violated generators will be defined as 
 \begin{align}
     \nu_P &= \frac{\sum_{g \in \mathcal{G}\setminus \{b\}} \mathbf{1} \left[ P_g < \underline{P_g} \cup P_g > \overline{P_g} \right]}{|\mathcal{G}\setminus\{b\}|} * 100.
 \end{align} 

 \paragraph{Thermal limit violations}
 Thermal limit violations will be discussed alongside real power violations. As part of the DC-OPF constraints, thermal limits are enforced as follows: 
 \begin{align}
     |P_{i,j}| \leq \overline{S}_{i,j} \forall (i,j) \in \mathcal{E}, \\
 \end{align}
  where $\mathcal{E}$ contains the set of all lines in a system, $P_{i,j}$ denotes the real power flowing from bus $i$ to bus $j$, and $\overline{S}_{i,j}$ denotes the thermal limit of line $(i,j)$. In AC power flow, the reactive power flow $Q_{i,j}$ is considered and the percentage of violated thermal limits is defined as 
  \begin{align}
      \nu_{S_{i,j}} &= \frac{\sum_{(i,j) \in \mathcal{E}} \mathbf{1} \left[ \sqrt{P_{i,j}^2 + Q_{i,j}^2} > \overline{S}_{(i,j)} \right] }{|\mathcal{E}|} * 100.
  \end{align}
% The cumulative
% count is

% \begin{equation}
%   \label{eq:Qtotal}
%   \mathcal{V}_Q(b) \;=\; \sum_{s \in \mathcal{S}(b)} \nu_Q(b, s).
% \end{equation}

% For each converged scenario, we also track the voltage exceedance magnitude $\mu_V(b,s) = \sum_{i \in \mathcal{N}} |V_i^{(s)} -
% V_{i,\mathrm{lim}}|$ and the normalized reactive exceedance
% $\mu_Q(b,s) = \sum_{g \in \mathcal{G} \setminus \{b\}}
% |Q_g^{(s)} - Q_{g,\mathrm{lim}}| / q_{g,\mathrm{rated}}$.
% Their per-scenario means over jointly-converged scenarios are
% denoted $\bar{\mu}_V$ and $\bar{\mu}_Q$ respectively.

\paragraph{Reduction metrics}
The improvement in violations achieved by the optimized slack bus relative to
the default is reported as

\begin{align}
  \Delta V_{\mathrm{viol}}
    &\;=\; \mu_V\!\left(b^{*}_{\mathrm{opt}}\right)
         - \mu_V\!\left(b^{*}_{\mathrm{def}}\right),
  \label{eq:deltaV} \\[4pt]
  \Delta Q_{\mathrm{viol}}
    &\;=\; \mu_Q\!\left(b^{*}_{\mathrm{opt}}\right)
         - \mu_Q\!\left(b^{*}_{\mathrm{def}}\right).
  \label{eq:deltaQ}
\end{align}

\noindent
Negative values of $\Delta V_{\mathrm{viol}}$ and $\Delta Q_{\mathrm{viol}}$
indicate that the optimized slack bus produces smaller average bound violations, reflecting a more physically feasible operating point under stressed conditions.

\subsection{Lexicographic Scoring and Candidate Selection}

Each candidate slack bus $b \in \mathcal{G}$ is assigned a composite score
$\boldsymbol{\sigma}(b)$ defined by the ordered tuple

\begin{equation}
  \boldsymbol{\sigma}(b) \;=\;
  \Bigl(\,
    \Gamma(b),\;
    -\bigl[\mu_V(b) + \mu_Q(b)\bigr], \overline{P}(b)
  \Bigr).
\end{equation}

\noindent

Candidates are ranked lexicographically: convergence count $\Gamma(b)$ is
maximized first, total violation magnitude $\mu_V + \mu_Q$ are minimized
second (hence the negation), and generator maximum capacity is used as a final tie-breaker.  The optimized slack bus is therefore

\begin{equation}
  b^{*}_{\mathrm{opt}}
  \;=\; \operatorname*{arg\,max}_{b \,\in\, \mathcal{G}}\;
        \boldsymbol{\sigma}(b),
\end{equation}

\noindent
where the $\operatorname{arg\,max}$ operates under lexicographic ordering.

\section{Numerical Results}

The overall results for maximum loading and voltage and reactive power violations for the default versus the optimized slack bus are shown in Table \ref{tab:total_results}. 
With the presented  methodology, the system CPF can fail either when the DC-OPF becomes infeasible (indicating the $\lambda$-scaled load cannot be met without violating DC-system constraints), or when the Jacobian of the AC-PF becomes singular under the generator dispatch obtained by DC-OPF (indicating that the real and reactive power balance at each bus cannot be solved). This difference is denoted in the column titled \textbf{C.O.F.} (cause of failure).

\begin{table}[h!]
  \centering
  \caption{%
    Constraint violations with the traditional CPF versus DC-OPF CPF.
  }
  \label{tab:cpf_method}
  \setlength{\tabcolsep}{2pt}
  \renewcommand{\arraystretch}{1.2}
  \small
  \begin{tabular}{l r r r r }
    \toprule
    \multirow{2}{*}{\textbf{Network}}
      & \multicolumn{2}{c}{\textbf{Traditional} }
      & \multicolumn{2}{c}{\textbf{DC-OPF} } \\
    \cmidrule(lr){2-3} \cmidrule(lr){4-5}
      & $\nu_{S_{ij}}$  (\%) & $\nu_{P_{g}}$(\%)&  $\nu_{S_{ij}}$  (\%)& $\nu_{P_{g}}$(\%)\\
    \midrule
    \texttt{57}
      & 0   &  0  & 0
      & 0    \\
    \texttt{118}
      & 7.5   &  0  & 4.3
      & 0    \\
    \texttt{300}
      & --  & 18.8   & --
      & 0  \\
    \texttt{1354pegase}
      & 0.3  & 0   & 0.1
      & 0  \\
    \texttt{1888rte}
      & 20.3  & 54.0   & 17.2
      & 0  \\
    \texttt{2869pegase}
      & 0.2 & 0  & 0.4
      & 0 \\
    \texttt{6495rte}
      & -- & 1.1  & --
      & 0  \\
    \bottomrule
  \end{tabular}
    \vspace{1.5ex}
  % \normalsize
  \begin{flushleft}
  \footnotesize
    \textit{Note:} 
    $\nu_{S_{ij}}$ denotes the percentage of lines where the apparent power flow exceeds the thermal limit, $|S_{ij}| > \overline{S_{ij}}$. $\nu_{P_{g,i}}$ denotes the percentage of generators (aside from the slack generator) where the generator dispatch exceeds the upper or lower generator bounds, $P_{g} > \overline{P_{g}} ||P_{g} < \underline{P_{g}} $.
  \end{flushleft}
\end{table}

\subsection{Comparison of CPF Methods}
Table \ref{tab:cpf_method} compares the system violations in the solutions obtained by the different CPF methods. Results were calculated using the $\lambda_{max}^{def}$ shown in Table \ref{tab:total_results} with the default slack bus. 

Under the DC-OPF methodology, the generator dispatch is guaranteed to adhere to generator upper and lower bounds, and to an approximation of line thermal limits (the DC-OPF line constraints limit the real power flow on the line, rather than apparent power flow). This means that the AC thermal limits can still be violated when reactive power flow is considered, as well.  \texttt{case300} and \texttt{case1888rte} demonstrate the improved performance of the DC-OPF methodology. These test cases produce solutions with 18\% and 54\% of generators violating their upper bounds. The proposed methodology offers slight improvements on thermal limit violations in all cases aside from \texttt{case2869pegase}, where the percentage of violated lines slightly increases. Line violations are not considered in \texttt{case300} and \texttt{case6495rte}, since the test cases do not include line limits.

\begin{table}[h!]
  \centering
  \caption{Comparison of Default vs. Optimized Slack Bus Assignment.}
  \label{tab:total_results}
  \renewcommand{\arraystretch}{1}
  \setlength{\tabcolsep}{4pt}
  \small
  \begin{tabular*}{\columnwidth}{@{\extracolsep{\fill}} l r c c @{}}
    \toprule
    \textbf{Network} & \textbf{Cands.} & $\textbf{Slack Bus}_{(def, opt)}$ & \textbf{C.O.F} \\
    \midrule
    \texttt{57}         & 7   & (1, 2)    & AC-PF    \\
    \texttt{118}        & 54  & (69, 69)   & DC-OPF    \\
    \texttt{300}        & 69  & (7049, 233) & AC-PF   \\
    \texttt{1354pegase} & 260 & (4231, 1001) & AC-PF  \\
    \texttt{1888rte}    & 272 & (1320, 1356) & AC-PF    \\
    \texttt{2869pegase} & 510 & (4231, 32) & AC-PF  \\
    \texttt{6495rte}    & 493 & (4706, 641) & DC-OPF  \\

    \midrule \addlinespace[0.15pt]
    \textbf{Network} & $\lambda_{\max}^{(def, opt)}$ & $\overline{\mu_V}_{(def, opt)}$ & $\overline{\mu_Q}_{(def, opt)}$ \\
    \midrule
    \texttt{57}         & (1.58, 1.58)  & (0.066, 0.066)  & (100.6, 95.7) \\
    \texttt{118}        & (1.34, 1.34)  & (0, 0)  & (57.5, 57.5) \\
    \texttt{300}        & (1.27, 1.35)  & (0.71, 0.1)  & (220.6, 111.2) \\
    \texttt{1354pegase} & (1.12, 1.12)  & (0.015, 0.017)  & (180.78, 167.08) \\
    \texttt{1888rte}    & (1.31, 1.31)  & (0.007, 0.006)  & (33.08, 25.12) \\
    \texttt{2869pegase} & (1.11, 1.11)  & (0.005, 0)  & (185.9, 160.6) \\
    \texttt{6495rte}    & (1.039, 1.047) & (0.002, 0.004) & (10.55, 12.23) \\
    \bottomrule
  \end{tabular*}

  \smallskip
  \begin{minipage}{\linewidth}
    \footnotesize
    \textit{Note:} 
    % Results are presented as a pair for (default, optimized) cases. $\lambda_{\max}$ denotes the nose-point loading factor. 
    $\overline{\mu_V}$ and $\overline{\mu_Q}$ denote the average voltage magnitude and reactive power violations, respectively. \textbf{Cands.} reports the number of slack bus candidates. \textbf{C.O.F} denotes the cause of failure at the point of maximum loading. 
  \end{minipage}
\end{table}

\subsection{Impact on Maximum Loading and Bound Violations}

 Table \ref{tab:total_results} demonstrates how changing the location of the slack bus can improve the AC-PF solution quality. In two test cases (\texttt{case300} and \texttt{case6495rte}), the optimal slack bus location actually increases the maximum loading factor. 
In all test cases except \texttt{case6495rte}, the optimal slack bus decreases the average voltage violation and reactive power violation. In \texttt{case6495rte}, the average violations slightly increase due to the higher loading factor. Because \texttt{case118} has the same default and optimal slack bus, this case will be excluded from the remainder of the analysis.
 
 The default and optimized slack bus labels are based on the bus index labels from the MATPOWER case files. These indices are non-consecutive, so some bus labels are unintuitive (for instance, the default bus in \texttt{case1354pegase} is 4231, despite this network only having 1354 buses).

 Table \ref{tab:percentiles} compares the $\lambda_{\max}$, average magnitude of voltage violations, and average magnitude of reactive power violations between the default and optimal slack and every other generator in the system. 
For \texttt{case300}, the  $\lambda_{\max}$ at the default slack bus is in the bottom quartile of the maximum loading factors for all system generators, while the $\lambda_{\max}$ for \texttt{case6945rte} is slightly above the system median. 

The impact of the optimal slack bus on average voltage violation is mixed, since these violation magnitudes are minimal compared to reactive power violations. The default slack bus produces average reactive power violations that are consistently above the median (aside from \texttt{case6495rte}), while the optimal slack bus falls on the lower half of the distribution. This is significant because even among generators that do not achieve the system maximum $\lambda_{max}$, the optimal slack bus can improve the magnitude of reactive and voltage violations. 

 \begin{table}[h!]
  \centering
  \caption{%
Percentile statistics for default and optimal bus for maximum loading factor $\lambda_{\max}$, average magnitude of Q violations $\mu_Q$, and average magnitude of V violations $\mu_V$.
  }
  \label{tab:percentiles}
  \setlength{\tabcolsep}{2.5pt}
  \renewcommand{\arraystretch}{1}
  \small
  \begin{tabular}{l  r r r r r r}
    \toprule
    & \multicolumn{3}{c}{\textbf{Default Bus}} & \multicolumn{3}{c}{\textbf{Optimized Bus}} \\
    \cmidrule(lr){2-4} \cmidrule(lr){5-7}
    \textbf{Network} & 
      $\lambda_{\max}$(\%) & $\mu_V$(\%) & $\mu_Q$(\%) &
      $\lambda_{\max}$(\%) & $\mu_V$(\%) & $\mu_Q$ (\%) \\
    \midrule
    \texttt{57}
       & 100 & 40.7 & 52.5 & 100 & 52.5 & 11.9 \\
    % \texttt{118}
    %    & 9.1 & 76.4 & 98.2 & 1 & 76.4 & 10.9 \\
    \texttt{300}
       & 22.2 & 100 &  98.4 & 100 & 96.3 &  30.7 \\
    \texttt{1354pegase}
       & 100 & 38.7 &  55.2 & 100 & 96.3 &  0.6 \\
    \texttt{1888rte}
       & 100 & 69.9 & 49.1 & 100 & 55.2 & 0.6 \\
    \texttt{2869pegase}
       & 100 & 9.3 & 69.8 & 100 & 0 & 39.5 \\
    \texttt{6495rte}
       & 70.0 & 10.0 & 20.0 & 100 & 60.0 & 40.0\\
    \bottomrule
  \end{tabular}
\end{table}

It is important to note that a lack of convergence cannot be directly equated to a lack of solution. The AC power flow solver may fail to converge due to poor starting points, large step sizes, or singular Jacobian matrices from intertemporal constraints \cite{BakerSingular13}. The results presented here demonstrate how under the same solver conditions, the slack bus location can impact solution quality.

\begin{table*}[h!]
  \centering
  \caption{%
    Transmission loss comparison between the default and optimized slack bus assignments at base-case loading ($\lambda = 1$) and stressed loading ($\lambda = 0.95\,\lambda_{\max}$).%
  }
  \label{tab:losses}
  \setlength{\tabcolsep}{5pt}
  \renewcommand{\arraystretch}{1.2}
  \small
  \begin{tabular}{l r r r r r r}
    \toprule
    \multirow{2}{*}{\textbf{Network}}
      & \multicolumn{3}{c}{\textbf{Base case} ($\lambda = 1$)}
      & \multicolumn{3}{c}{\textbf{Stressed} ($\lambda = 0.95\,\lambda_{\max}$)} \\
    \cmidrule(lr){2-4} \cmidrule(lr){5-7}
      & {$P_{\mathrm{def}}$ (MW)} & {$P_{\mathrm{opt}}$ (MW)} & {$\Delta P$ (\%)} 
      & {$P_{\mathrm{def}}$ (MW)} & {$P_{\mathrm{opt}}$ (MW)} & {$\Delta P$ (\%)} \\
    \midrule
    \texttt{57}
      & 45.78   &  45.97   & $-0.42$
      & 46.32   &  46.51   & $-0.41$ \\
    \texttt{300}
      & 202.83  & 194.08   & $+4.31$
      & 342.60  & 273.27  & $+20.24$ \\
    \texttt{1354pegase}
      & 928.20  & 857.72   & $+7.59$
      & 1054.47  & 966.19   & $+8.37$ \\
    \texttt{1888rte}
      & 319.24  & 310.63   & $+2.70$
      & 564.73  & 547.79   & $+3.00$ \\
    \texttt{2869pegase}
      & 2033.23 & 1681.06  & $+17.32$
      & 2181.27 & 1853.66  & $+15.02$ \\
    \texttt{6495rte}
      & 1291.24 & 1324.99  & $-2.61$
      & 1248.18 & 1277.22  & $-2.33$ \\
    \bottomrule
           & {$Q_{\mathrm{def}}$ (MVAR)} & {$Q_{\mathrm{opt}}$ (MVAR)} & {$\Delta Q$ (\%)} 
      & {$Q_{\mathrm{def}}$ (MVAR)} & {$Q_{\mathrm{opt}}$ (MVAR)} & {$\Delta Q$ (\%)} \\
    \midrule 
       \texttt{57}
      & 174.09   &  173.74   & $+0.20$
      & 190.92   &  190.63   & $+0.15$ \\
    \texttt{300}
      & 4238.62  & 4410.86  & $-4.06$
      & 5103.62  & 5043.33  & $+1.18$ \\
    \texttt{1354pegase}
      & 11847.93  & 10962.44   & $+7.47$
      & 13312.75  & 12211.17   & $+8.27$ \\
    \texttt{1888rte}
      & 12488.07  & 12501.01   & $-0.1$
      & 14537.05  & 14466.00   & $+0.49$ \\
    \texttt{2869pegase}
      & 25512.64 & 21444.54  & $+15.95$
      & 27528.46 & 23668.81  & $+14.02$ \\
    \texttt{6495rte}
        & 23585.39 & 23487.40  & $+0.42$
        & 23899.95 & 23848.51  & $+0.22$ \\ 
    \bottomrule
  \end{tabular}
    \vspace{1.5ex}
  \normalsize
  \begin{flushleft}
    \textit{Note:} 
    $\lambda_{\max} = \min(\lambda_{\max}^{\mathrm{def}},\,\lambda_{\max}^{\mathrm{opt}})$ is the lower of the two per-bus nose-point loading factors, each computed under the same slack configuration.
    $\Delta P$ is defined as $(P_{\mathrm{def}} - P_{\mathrm{opt}}) / P_{\mathrm{def}} \times 100\%$; positive values indicate that the optimized slack bus reduces transmission losses. $\Delta Q$ is defined similarly.
  \end{flushleft}
\end{table*}

\subsection{Impact on Losses}
As previous works indicate, informed selection of slack bus location can also have positive impacts on lowering transmission losses \cite{ColettaJ17}. Since our primary objective was to improve power flow convergence, any changes in transmission losses are incidental. In this section we compare the transmission losses between the default slack bus and the optimized location, under a normal loading case ($\lambda = 1$) and a stressed loading case ($\lambda = 0.95\cdot \lambda_{max}^{def})$. The overall results are tabulated in Table \ref{tab:losses}.

A slack bus location optimized for AC power flow convergence does not always equate to a slack bus location optimized for losses; for instance, the optimized slack bus causes increased real power losses under both default and stressed loading in the \texttt{6495rte} test case. The reactive power losses tell a different story. Even in cases where the optimized slack bus increased reactive power losses under base loading (\texttt{case300} and \texttt{case1888rte}), when the system is stressed, the optimal slack bus shows improvements in reactive power losses. This suggests a relationship between system violations and line losses.

\begin{figure*}[t]
    \centering 
    \includegraphics[width=0.75\textwidth]{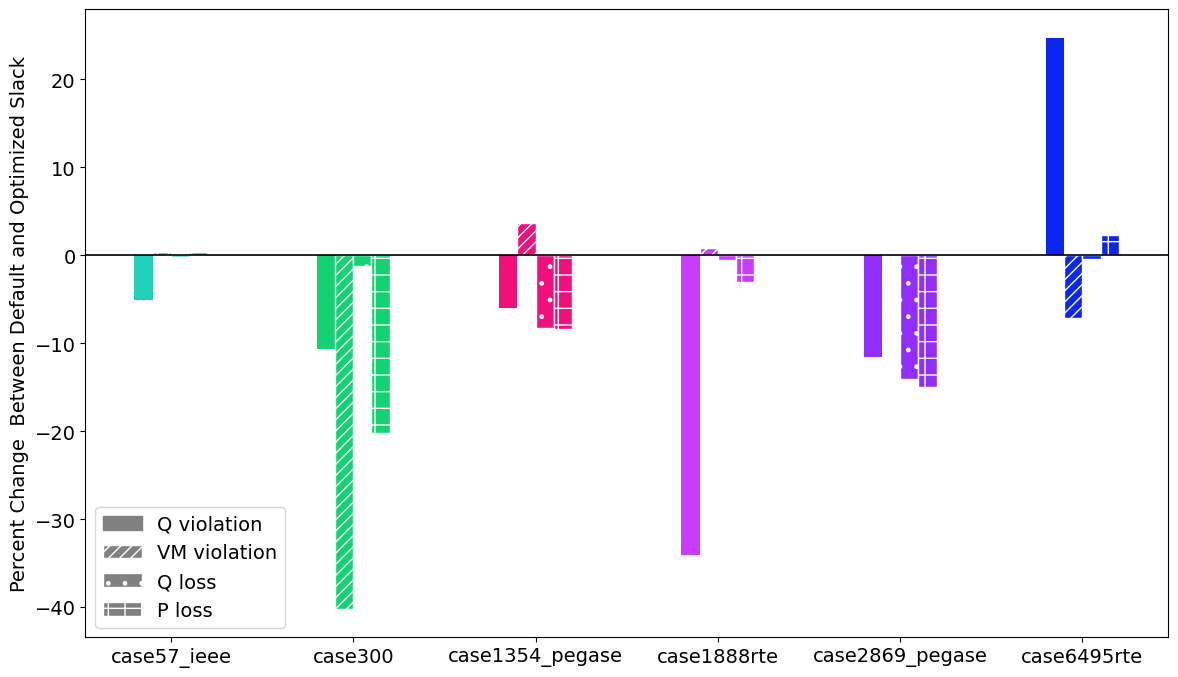}
    \label{fig: feat_reduction}
    \caption{Change in violations and line losses between the default and optimized slack bus. Change is calculated by $\frac{m_{opt} - m_{def}}{m_{def}}*100$ for each value $m$.}
\end{figure*}

Finally, Figure 2 summarizes the impact of switching the slack bus on different system features, including average reactive power and voltage violation, and average reactive power losses and real power losses. Values below 0 show an improvement when switching to the optimal slack bus. 
Selecting the optimal slack bus has variable impacts on individual test cases, though generally is shown to improve the quality of the power flow solution. In \texttt{case57}, \texttt{case300}, and \texttt{case1888rte}, switching the slack bus has the most significant impact on the bound violations, while in \texttt{case1354} and \texttt{case2869}, the improvements in line losses are most noteable. The most prominent outlier  is \texttt{case6495}, where changing the slack bus increases the magnitude of the reactive power violations, though this is likely because the optimal slack bus increased the system maximum loading. 
Overall, the switching the slack bus generally has a positive impact on the solution quality.

\section{Conclusion}
In this paper, we examine the impact of  slack bus location on power flow solution quality in some popular, larger test cases. We also introduce a new methodology for system loadability studies that adheres to system constraints and generates more realistic scenarios. Results on seven test cases indicate that changing the slack bus location can reduce the magnitude of bound violations by up to 40\%, and in some cases can even increase the point of maximum loading. Empirically, these optimal slack bus locations can cause reduced real and reactive power losses, as well. We hope that this work gives researchers a simple tool to improve the performance of their test cases when studying heavily loaded power grids. 

Though this paper presents a novel metric for determining the optimal slack bus location that is not explored in existing research, there are a few notable limitations to the selection methodology presented. First, the optimization problem is solved using a brute-force approach, and so the optimal solution cannot be guaranteed. Second, though multiple criteria (convergence rate, bound violations, and transmission losses) are analyzed, buses are scored using a lexicographic approach rather than a multi-objective criteria. Finally, this paper does not provide an explanation of why certain slack bus locations cause improved convergence rates or smaller bound violations; the relationship between slack bus selection and generator size or network topology could be the primary contributor to optimal slack bus selection.
Future work can explore other methods of improving power flow convergence and bound violations in heavily stressed networks, such as the use of distributed slack buses, improving warm-start initializations (perhaps aided by machine learning \cite{10472261}), or speeding up holomorphic load embedding methods, which have been shown to improve optimal power flow convergence success on smaller networks \cite{lange2020learningsolveacoptimal}.

\bibliographystyle{IEEEtran}
\bibliography{references}

\end{document}